\pdfoutput=1
\documentclass[aps,prl,reprint,superscriptaddress,longbibliography,amsmath,amssymb,floatfix]{revtex4-2}

\usepackage[T1]{fontenc}
\usepackage{graphicx}
\usepackage{bm}
\usepackage{booktabs}
\usepackage{array}[=2016-10-06]
\usepackage[dvipsnames]{xcolor}
\usepackage[hidelinks]{hyperref}

\newcommand{\geff}{g^*_{\rm eff}}
\newcommand{\kScm}{\mathrm{kS\,cm^{-1}}}
\newcommand{\SMsec}[1]{\cite[Sec.~\ref{SM-#1}]{SM}}

\newcommand{\nc}{\nu_{\rm c}}
\newcommand{\nph}{\nu_{0}}
\newcommand{\Gph}{\Gamma_{0}}
\newcommand{\sD}{\sigma_{\rm D}}
\newcommand{\kS}{\mathrm{kS\,cm^{-1}}}
\newcommand{\para}[1]{\par\smallskip\noindent\textit{#1}\ }

\begin{document}

\title{Cyclotron-Resonant Control of Phonon Magnetism and Damping in PbTe}

\author{Esteban Marulanda}
\affiliation{Instituto de F\'isica, Universidade de S\~ao Paulo, 05508-090 S\~ao Paulo, SP, Brazil}
\author{Sofia V. Lopes}
\affiliation{Instituto de F\'isica, Universidade de S\~ao Paulo, 05508-090 S\~ao Paulo, SP, Brazil}
\author{Laura O. Dias}
\affiliation{Instituto de F\'isica, Universidade de S\~ao Paulo, 05508-090 S\~ao Paulo, SP, Brazil}
\author{Nicolas M. Kawahala}
\affiliation{Instituto de F\'isica, Universidade de S\~ao Paulo, 05508-090 S\~ao Paulo, SP, Brazil}
\author{Fuyang Tay}
\affiliation{Department of Electrical and Computer Engineering, Rice University, Houston, Texas 77005, USA}
\affiliation{Applied Physics Graduate Program, Smalley-Curl Institute, Rice University, Houston, Texas 77005, USA}
\author{Hongjing Xu}
\affiliation{Department of Physics and Astronomy, Rice University, Houston, Texas 77005, USA}
\author{Paulo H. O. Rappl}
\affiliation{Instituto Nacional de Pesquisas Espaciais, S\~ao Jos\'e dos Campos, SP 12201-970, Brazil}
\author{Eduardo Abramof}
\affiliation{Instituto Nacional de Pesquisas Espaciais, S\~ao Jos\'e dos Campos, SP 12201-970, Brazil}
\author{Andrey Baydin}
\affiliation{Department of Electrical and Computer Engineering, Rice University, Houston, Texas 77005, USA}
\affiliation{Smalley-Curl Institute, Rice University, Houston, Texas 77005, USA}
\affiliation{Rice Advanced Materials Institute, Rice University, Houston, Texas 77005, USA}
\author{Junichiro Kono}
\affiliation{Department of Electrical and Computer Engineering, Rice University, Houston, Texas 77005, USA}
\affiliation{Department of Physics and Astronomy, Rice University, Houston, Texas 77005, USA}
\affiliation{Smalley-Curl Institute, Rice University, Houston, Texas 77005, USA}
\affiliation{Rice Advanced Materials Institute, Rice University, Houston, Texas 77005, USA}
\affiliation{Department of Materials Science and NanoEngineering, Rice University, Houston, Texas 77005, USA}
\author{Felix G. G. Hernandez}
\email{felixggh@if.usp.br}
\affiliation{Instituto de F\'isica, Universidade de S\~ao Paulo, 05508-090 S\~ao Paulo, SP, Brazil}

\begin{abstract}
Circularly polarized (axial) phonons can carry magnetic moments far larger than the ionic estimate, but how itinerant carriers modify these moments and the phonon damping remains open. We tune the hole cyclotron resonance of an epitaxial PbTe film through its soft transverse-optical phonon and resolve both circular phonons by terahertz magnetospectroscopy at $1.6$~K up to $7$~T. The finite time window of the measurement is included in the model. Near the crossing field of $1.19$~T, the phonon that rotates with the holes broadens, whereas the counter-rotating phonon follows more weakly, as set by the elliptical hole orbits of the tilted $L$ valleys. The splitting of the two dressed phonons changes sign there. Expressed as an effective $g$ factor, it goes from $-0.21\pm0.02$ at $0.8$~T to $0.11\pm0.01$ at $1.5$~T and nearly vanishes at $7$~T. With the measured carrier conductivity of each channel, one real coupling constant describes both the sign change of the splitting and the maximum of the damping, as expected for the self-energy of a phonon coupled to the cyclotron motion. The coupling between the phonon and the co-rotating holes, $0.037$~THz, is weaker than the damping of the cyclotron resonance, so the two modes cross without an anticrossing.
\end{abstract}

\maketitle

\begin{figure}[t]
\centering
\includegraphics[width=\columnwidth]{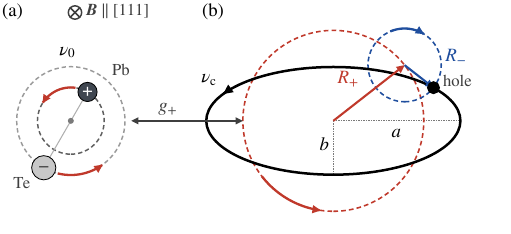}
\caption{Circular motions in PbTe for $\bm B\parallel[111]$. (a)~Co-rotating component of the polar TO ($T_{1u}$) phonon~\cite{Baydin2022}, of frequency $\nu_0$. Pb and Te circulate in the same sense and in antiphase, on radii inversely proportional to their masses; their opposite Born charges give opposing current loops, whose difference sets the net ionic moment~\cite{Juraschek2019}. (b)~Orbit of a hole in a tilted $L$ valley, of frequency $\nu_{\rm c}$, as the sum of a co-rotating and a counter-rotating circular motion of radii $R_+$ and $R_-$. The field tunes $\nu_{\rm c}$ through $\nu_0$; $g_+$ is the coupling of the phonon to the co-rotating carrier motion.}
\label{fig:mech}
\end{figure}

When the ions of a crystal move on circular rather than linear paths, the lattice vibration carries angular momentum~\cite{ZhangNiu2014,ZhangNiu2015}. Such axial phonons~\cite{Juraschek2025} have been observed in monolayer hexagonal lattices~\cite{Zhu2018}, $\alpha$-HgS~\cite{Ishito2023} and quartz~\cite{Ueda2023}, and theory predicts that axial chiral phonons can emerge at the surfaces and interfaces of all crystalline materials~\cite{27k7-1zv3}. They have been linked to the phonon thermal Hall~\cite{Grissonnanche2020}, Einstein--de Haas~\cite{ZhangNiu2014,Dornes2019,Tauchert2022} and Barnett~\cite{Davies2024} effects and to the effective magnetic fields of driven phonons~\cite{Nova2017,Luo2023,Basini2024}. In an ionic crystal, the circulating ions give an optical phonon an orbital magnetic moment~\cite{Juraschek2017,Juraschek2019} [Fig.~\ref{fig:mech}(a)], and a magnetic field splits the two circular phonons, as first observed in paramagnetic CeF$_3$~\cite{Schaack1976}. What sets the size of these moments, and how they can be controlled, are open questions~\cite{CuiChiralitySelective,shabalaphonomagnetic,huangultrafast,n11w-csdh,Ueda23112026,raomeasuring,pq5m-32wj,r43h-ch8r,SUN20261,adfm.202518545,adfm.202512707,adma.75389,adma.75346,adfm.75593}.

\begin{figure*}[t]
\centering
\includegraphics[scale=1]{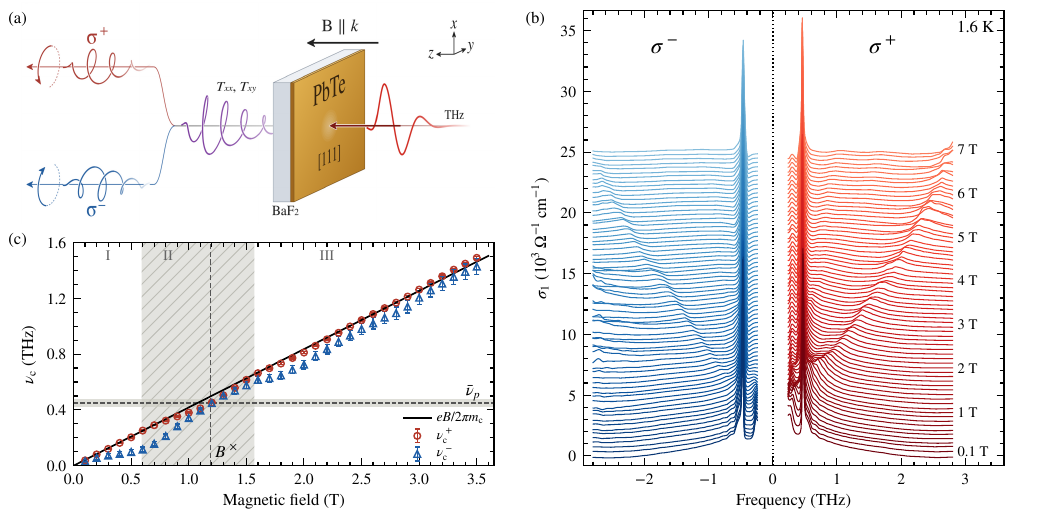}
\caption{Circular terahertz conductivity of PbTe. (a)~Faraday geometry, with the channels co-rotating ($\sigma^+$) and counter-rotating ($\sigma^-$) with the holes. (b)~Real part of the conductivity obtained from the measured traces (in $10^3~\Omega^{-1}\,\mathrm{cm}^{-1}$) from $0.1$ to $7$~T in steps of $0.1$~T, with $\sigma_1^-$ at negative frequency. Successive spectra are offset by $0.36$. The time window affects the height and the width of the phonon peaks; the corrected parameters, after the full decay of the phonon is recovered with the windowed model (Sec.~\ref{SM-sec:fits} of the Supplemental Material), are given in Fig.~\ref{fig:params}. (c)~Cyclotron frequencies $\nu_{\rm c}^\pm$ of the holes of the tilted valleys and linear law with $m_{\rm c}=0.067\,m_e$ (line). The horizontal band is centered on the mean phonon frequency $\bar\nu_p$ and has the zero-field phonon width; the hatched region is regime~II ($0.59$--$1.57$~T), and $B^\times=1.19$~T marks the crossing.}
\label{fig:spectra}
\end{figure*}

For the transverse-optical (TO) phonon of PbTe, the harmonic first-principles phonon magneton, $0.02\,\mu_{\rm N}$~\cite{Juraschek2019}, corresponds to an effective $g$ factor of $1.1\times10^{-5}$ in the definition used below, whereas the splitting measured at $50$~K between $9$ and $25$~T gives $0.043$~\cite{Baydin2022}, about $4\times10^3$ times more. In the most recent classification, these circularly polarized modes are axial but achiral~\cite{Juraschek2025}. Moments far above the ionic estimate have also been reported in Pb$_{1-x}$Sn$_x$Te~\cite{Hernandez2023}, Cd$_3$As$_2$~\cite{Cheng2020}, monolayer MoS$_2$~\cite{Mustafa2025} and a polar antiferromagnet~\cite{Wu2023}, and in a ferromagnetic Weyl semimetal the magnetization splits the circular phonons even at zero field~\cite{Che2025}.

Several mechanisms compete to explain such large moments~\cite{Bonini2023,Chaudhary2026,Merlin2024}: field-induced (morphic) terms in the force constants and effective charge, invoked for PbTe at high field~\cite{Anastassakis1971,Anastassakis1972b,Anastassakis1972,Baydin2022}; the adiabatic orbital response of the band electrons, invoked for Pb$_{1-x}$Sn$_x$Te~\cite{Ren2021,Hernandez2023}; the phonon Hall viscosity of free carriers~\cite{ChenW2025}; and hybridization with an electronic excitation of similar frequency, as for crystal-field transitions in magnets~\cite{Chaudhary2024}. For free carriers, this excitation is the cyclotron resonance (CR), which adds the carrier orbit to the phonon moment when the two motions coincide in frequency and handedness. In the Dirac semimetal Cd$_3$As$_2$, a large phonon moment was attributed to this coupling and quantified from the low-field splitting with an undamped coupled-mode model~\cite{Cheng2020}. Yet which part of the splitting and of the damping of each circular phonon comes from free carriers has not been determined. The measurement itself is part of the difficulty: in terahertz time-domain spectroscopy the substrate reflection limits the usable trace to about $10$~ps, so the phonon line is broadened by the time window, and near a cyclotron resonance this broadening depends on the field~\cite{HernandezWindow}.

PbTe is well suited for isolating a handedness-selective carrier contribution. It is a narrow-gap semiconductor with light, mobile holes and a multivalley, anisotropic Fermi surface~\cite{Burke1970,Akiba2018}. Its soft TO phonon is tied to the strong lattice anharmonicity and low lattice thermal conductivity that underlie its thermoelectric performance~\cite{Delaire2011,PhysRevX.10.041029}. The holes circulate in a sense fixed by their charge [Fig.~\ref{fig:mech}(b)], so a coupling to the CR should act mainly on the circular phonon that rotates with them. The high-field study of PbTe set this mechanism aside, because the CR lay far above the phonon frequency~\cite{Baydin2022}; the hole CR, however, could reach the phonon frequency near $1$~T.

Here, we tune the hole CR through the TO phonon of an epitaxial PbTe film and resolve both circular phonons through the crossing, between $0.1$ and $7$~T. The splitting of the two phonons is negative below the crossing and positive above it, and the difference of their widths is largest close to the crossing. Two results apply beyond PbTe. First, the splitting and the damping have a common origin: both follow the complex carrier conductivity of the phonon's own circular channel, with the same coupling constant. Second, the elliptical orbits of the tilted $L$ valleys pass part of the resonance to the counter-rotating phonon, so the shape of the carrier orbit sets the handedness selectivity.

\textit{Experiment}---The sample is a 520-nm-thick PbTe film grown by molecular-beam epitaxy on BaF$_2$(111), with a hole mobility of about $2\times10^4~\mathrm{cm^2\,V^{-1}s^{-1}}$ \SMsec{sec:experimental}. Terahertz time-domain spectroscopy was performed in transmission at $1.6$~K in the Faraday geometry, $\bm B\parallel\bm k\parallel[111]$ [Fig.~\ref{fig:spectra}(a)], up to $7$~T in steps of $0.1$~T. The transmitted components $T_{xx}$ and $T_{xy}$ give the circular transmissions $T_\pm=T_{xx}\pm iT_{xy}$ and, in the thin-film limit~\cite{Cheng2019}, the circular conductivities $\sigma^\pm$. In $\sigma^+$, the cyclotron-active channel~\cite{Hilton2012}, the electric field rotates with the holes; in $\sigma^-$, against them.

\textit{Two circular channels}---In the real part of the conductivity, $\sigma_1$ [Fig.~\ref{fig:spectra}(b)], the TO phonon is the sharp line at $0.45$~THz ($1.87$~meV) near zero field~\cite{Burkhard1977,Delaire2011,Baydin2022,Kawahala2023}. The CR is the band that moves outward with field, with a clear peak in $\sigma^+$ and a weaker feature in $\sigma^-$. It appears in $\sigma^-$ because the hole orbits are elliptical. The holes occupy four $L$ valleys, ellipsoids with a mass anisotropy $K=m_l/m_t=13$~\cite{Burke1970,Melngailis1971,Jensen1978,Akiba2018}. For $\bm B\parallel[111]$, three valleys are tilted by $\theta=70.53^\circ$ from the field, and their orbits, projected on the plane perpendicular to $\bm B$, are ellipses with axis ratio $b/a=(\cos^2\theta+K^{-1}\sin^2\theta)^{1/2}\simeq0.42$. An ellipse is the sum of two opposite circular motions of radii $R_\pm=(a\pm b)/2$ [Fig.~\ref{fig:mech}(b)], so for parabolic bands the CR weight of these valleys divides between the channels as $f_\pm=R_\pm^2/(R_+^2+R_-^2)$, that is, $f_+\simeq0.86$ and $f_-\simeq0.14$ \SMsec{sec:valleys}. 

The substrate reflection arrives $10.5$~ps after the main pulse, so the traces can be used up to $9$~ps. A cut at this time broadens the phonon and mixes it with the carrier background, by an amount that changes as the CR passes~\cite{HernandezWindow}. We therefore fit with a windowed model~\cite{HernandezWindow,Peretti2019} \SMsec{sec:fits}: the conductivity of each channel, a sum of holes and phonon, gives the transmitted spectra; these are transformed to the time domain, cut with the same window as the measured traces, transformed back to frequency, and fitted to the measured spectra. The phonon parameters are those of the conductivity before the cut, which is free of the effect of the window. The four traces of each field (two analyzer angles, two field directions) are fitted together. The holes enter as a positive distribution of cyclotron frequencies, without an assumed lineshape. The phonon is one oscillator, with a center $\nu_p^\pm$ and a width $\Gamma_p^\pm$ (full width) that are free at every field and in each channel; its strength and a static Gaussian spread of its frequency ($0.054$~THz full width) are common to all fields. At zero field the film is also compared with the bare substrate. The fit describes the traces within $0.2\%$ to $2.7\%$ [Fig.~\ref{SM-fig:sm-circular-conductivity-fits}].

The CR observed in Fig.~\ref{fig:spectra}(b) belongs to the holes of the tilted valleys. Its frequency \SMsec{sec:mass} [Fig.~\ref{fig:spectra}(c)] follows $\nu_{\rm c}=eB/(2\pi m_{\rm c})$ with $m_{\rm c}=(0.067\pm0.003)\,m_e$, in agreement with transport data~\cite{PhysRevB.103.205305}, and reaches the phonon at $B^\times=1.19\pm0.01$~T. We call regime~II the fields where the distance between the two is smaller than the CR half width, $\gamma\simeq0.2$~THz ($0.59$--$1.57$~T); the CR lies below the phonon in regime~I and above it in regime~III.

\begin{figure}[t]
\centering
\includegraphics[width=\columnwidth]{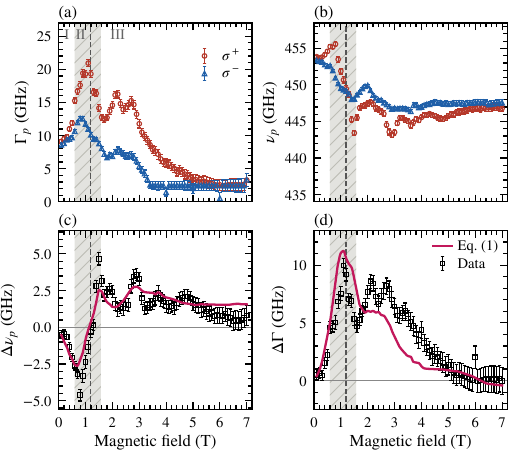}
\caption{Phonon parameters from the fit with the windowed model, in the co-rotating (red circles, $\sigma^+$) and counter-rotating (blue triangles, $\sigma^-$) channels: (a)~width and (b)~center. (c)~Splitting $\Delta\nu_p=\nu_p^--\nu_p^+$ and (d)~width difference $\Delta\Gamma=\Gamma_p^+-\Gamma_p^-$. Lines: Eq.~(\ref{eq:pole}) with the measured carrier conductivity and one constant, $\Lambda=1.19$~GHz per $\kScm$, for both quantities, both channels and all fields. Error bars are standard errors of the fit. The hatched band marks regime~II, and the dashed line marks the crossing at $B^\times=1.19$~T.}
\label{fig:params}
\end{figure}

\textit{Handedness-selective response}---At $0.1$~T the two channels agree in both phonon parameters (Fig.~\ref{fig:params}). With increasing field, $\Gamma_p^+$ [Fig.~\ref{fig:params}(a)] grows from $9$ to $21$~GHz at $1.1$~T and falls to $12$~GHz at $1.7$~T. $\Gamma_p^-$ has a much weaker maximum, from $9$ to $12.5$~GHz at $0.9$~T. The difference $\Delta\Gamma$ is therefore largest close to the crossing, $10.0\pm0.6$~GHz at $1.1$~T [Fig.~\ref{fig:params}(d)]. The center $\nu_p^+$ lies above $\nu_p^-$ below the crossing and below it afterwards, with a first minimum of $0.443$~THz at $1.5$~T. The splitting is $\Delta\nu_p=-4.6\pm0.4$~GHz at $0.8$~T, passes through zero at $1.3$~T and reaches $+4.7\pm0.4$~GHz at $1.5$~T [Fig.~\ref{fig:params}(c)].

The phonon parameters show a second structure between $2$ and $3$~T: $\Gamma_p^+$ rises again to $16$~GHz, $\Delta\Gamma$ to $8.6$~GHz and $\Delta\nu_p$ to $+3.6$~GHz. A possible origin is a second line of heavier holes, with a mass of about $0.16\,m_e$, which reaches the phonon frequency between $2$ and $3$~T \SMsec{sec:mass}. Above $5$~T the splitting and the width difference are small, at most $2$~GHz. In the following, we focus on the crossing with the stronger CR, which is resolved in Fig.~\ref{fig:spectra}(b).

The response follows the handedness of the orbit. The phonon that rotates with the holes is broadened by the CR about three times more than the other one. The counter-rotating phonon responds because the elliptical orbits give the CR a weight also in $\sigma^-$: relative to $\sigma^+$ it is $0.15$, in agreement with $f_-/f_+=0.16$ \SMsec{sec:valleys}.

\begin{figure}[t]
\centering
\includegraphics[width=\columnwidth]{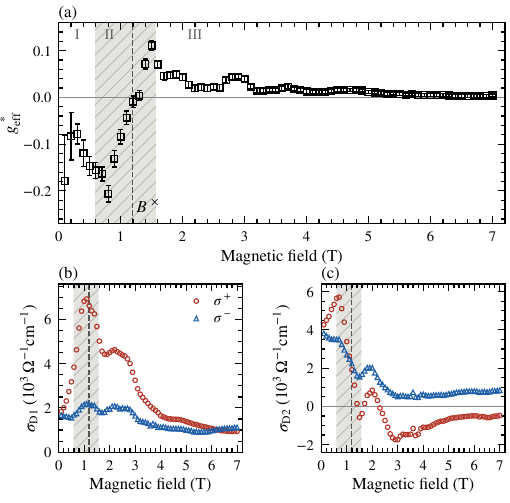}
\caption{(a)~Effective $g$ factor of the dressed phonons, from the splitting in Fig.~\ref{fig:params}(c). (b)~Real and (c)~imaginary parts of the conductivity of the holes at the phonon frequency, in the co-rotating (red circles) and counter-rotating (blue triangles) channels. Hatched band: regime~II; dashed line: $B^\times$.}
\label{fig:geff}
\end{figure}

\textit{Effective magnetic response}---We express the splitting as an effective $g$ factor, $\geff=h\Delta\nu_p/(2\mu_BB)$, as for PbTe and Pb$_{1-x}$Sn$_x$Te~\cite{Baydin2022,Hernandez2023}. This secant ratio coincides with a moment defined by the field derivative of a mode energy only where $\Delta\nu_p$ is linear in $B$ through the origin. Near the crossing, $\Delta\nu_p$ is nonlinear in $B$ and the modes are dressed by the carriers, so $\geff$ measures an effective magnetic response of the dressed phonons. It is $-0.21\pm0.02$ at $0.8$~T, changes sign close to the crossing and reaches $0.11\pm0.01$ at $1.5$~T [Fig.~\ref{fig:geff}(a)], about $2.5$ times the value reported at high field, $0.043\pm0.006$~\cite{Baydin2022}. The magnetic field thus tunes not only the size but also the sign of the response. It does not imply a larger moment of the ionic motion.

Above $3$~T, $\geff$ decreases, from $0.039\pm0.005$ at $3$~T to $0.012\pm0.003$ at $5$~T and $0.004\pm0.003$ at $7$~T. The CR then lies far above the phonon, and its influence on the phonon fades. The value of $0.043$ was obtained at $50$~K on a thicker film and at higher fields~\cite{Baydin2022}, so the two results are not directly comparable; at $1.6$~K and between $4$ and $7$~T, the splitting of our film is smaller.

\textit{Coupling to the carriers}---The vibrating lattice exerts a force on the holes, and the current it drives acts back on the ions. In linear response, this adds to the complex phonon frequency a self-energy proportional to the carrier conductivity at the phonon frequency, as in heavily doped $p$-type Si~\cite{PhysRevB.8.4734} and in the magnetophonon resonance of graphene~\cite{Ando2007,Goerbig2007}. For a coupling that acts on the holes as a uniform in-plane force \SMsec{sec:selfenergy},
\begin{equation}
  \nu_p^\pm-\frac{i\Gamma_p^\pm}{2}=\nu_0-\frac{i\Gamma_0}{2}-i\Lambda\,\sigma_{\rm D}^\pm(\nu_0),
  \label{eq:pole}
\end{equation}
where $\nu_0$ and $\Gamma_0$ describe the bare phonon, $\sigma_{\rm D}^\pm=\sigma_{\rm D1}^\pm+i\sigma_{\rm D2}^\pm$ is the conductivity of the holes in each channel at the phonon frequency, and $\Lambda$ is a coupling constant. The real part $\sigma_{\rm D1}$ broadens the line by $2\Lambda\sigma_{\rm D1}$, which we interpret as the decay of the phonon into intraband electron--hole excitations~\cite{Allen1972,Giustino2017}, and the imaginary part shifts it by $\Lambda\sigma_{\rm D2}$. Since the carrier density and mass enter only through $\sigma_{\rm D}^\pm$, one constant $\Lambda$ should hold for both channels at all fields.

The conductivity of the holes explains the pattern near the crossing. At $0.1$~T the two channels offer nearly the same $\sigma_{\rm D1}$, $1.8$ and $1.7~\kScm$. As the CR approaches the phonon, $\sigma_{\rm D1}^+$ rises to $6.9~\kScm$ at $1.1$~T, $3.2$ times $\sigma_{\rm D1}^-$ [Fig.~\ref{fig:geff}(b)], and $\sigma_{\rm D2}^+$ falls from positive values to zero just above the crossing [Fig.~\ref{fig:geff}(c)]. A real $\Lambda$ then gives a splitting that changes sign near the crossing and a width difference that is largest there: the CR pushes the co-rotating phonon up from below and down from above, whereas the absorption by the holes is largest where the two frequencies coincide \SMsec{sec:onecoupling}. This is what we observe.

We insert Eq.~(\ref{eq:pole}) into the fit of the traces, with $\Lambda$ as the only constant that couples phonon and holes. It gives $\Lambda=1.2\pm0.1$~GHz per $\kScm$ [lines in Figs.~\ref{fig:params}(c) and \ref{fig:params}(d)], where the error is that of the fit \SMsec{sec:lambda}. The splitting alone and the width difference alone ask for the same constant, $1.1$~GHz per $\kScm$. If $\Lambda$ is allowed to be complex, it stays close to real, with a phase of $-14^\circ$.

With this constant, the carriers contribute $4$~GHz to the zero-field linewidth, whose full value, including the static spread, is about $0.06$~THz. At the crossing they contribute $16$~GHz to $\Gamma_p^+$. The zero-field line is thus mostly limited by other processes, and the carriers control its field dependence.

In the picture of Fig.~\ref{fig:mech}, $\Lambda$ corresponds to the coupling $g_+$ of the phonon to the co-rotating carrier motion, $g_+=(\Lambda\sigma_0^+\gamma^+)^{1/2}$, with $\sigma_0^+$ and $\gamma^+$ the amplitude and the half width of the CR in $\sigma^+$ \SMsec{sec:selfenergy}. We obtain $g_+=0.037\pm0.002$~THz ($0.15$~meV). For the counter-rotating phonon, the weight of the elliptical orbits gives $g_-=(f_-/f_+)^{1/2}g_+\approx0.014$~THz. Without damping, phonon and CR would anticross by $2g_+\approx0.07$~THz. An anticrossing requires $g_+$ to exceed about half of the CR half width, $0.11$~THz, so the two modes cross and the coupling appears as a broadening and a dispersive shift of the phonon \SMsec{sec:regII}. The shift and its change of sign are visible because $\gamma\approx0.5\nu_0$ is small enough to leave a dispersive $\sigma_{\rm D2}$. The dimensionless constant $\lambda=2g_+^2/\nu_0^2=0.013$ is about seven times smaller than the $\lambda\approx0.09$ reported for Cd$_3$As$_2$ from an undamped model~\cite{Cheng2020}.

\textit{Beyond one coupling constant}---Equation~(\ref{eq:pole}) does not describe all the data. Around $1.5$~T the measured splitting is twice the calculated one, and $\Delta\Gamma$ falls to $4.7\pm0.5$~GHz at $1.6$~T, where Eq.~(\ref{eq:pole}) gives $7.6$~GHz. Between $3$ and $5$~T the measured $\Delta\Gamma$ is up to $4$~GHz larger. With all phonon frequencies and widths free at every field, the misfit is $10\%$ smaller than with one constant \SMsec{sec:lambda}. A coupling that acts on the holes as an electric field would also dress the effective charge of the phonon and make its line asymmetric, as in the charged-phonon and Fano effects~\cite{Rice1976,Fano1961,Cappelluti2012,Kuzmenko2009,Tang2010}, by an amount fixed by $\Lambda$ \SMsec{sec:sigma}. A test with a Fano line does not show this asymmetry: it finds a weaker one, of opposite sign \SMsec{sec:fisher}. A single field-like coupling is therefore not sufficient. Further contributions may come from a coupling that damps the phonon without dressing its charge, a carrier dependence of the soft-mode stiffness~\cite{Jiang2016,Stefanato2025}, or the orbital response of the band-edge electrons~\cite{Ren2021,Hernandez2023}.

\textit{Conclusions}---Tuning the hole CR of PbTe through its soft TO phonon separates the response of the axial phonon by handedness. The phonon that rotates with the holes broadens near the crossing, the counter-rotating one follows more weakly, as expected for elliptical hole orbits, and the splitting of the dressed phonons changes sign. One real coupling to the carrier conductivity of each channel describes the sign change of the splitting and the maximum of the damping together. The coupling to the co-rotating holes, $g_+=0.037$~THz, is too small for an anticrossing. Deviations just above the crossing call for contributions beyond this coupling. Because the response is tied to the carrier conductivity of the phonon's own circular channel, its size and sign can be tuned with the magnetic field and engineered through the carrier density, which is routinely controlled in narrow-gap semiconductors such as PbTe, whose soft phonon underlies its thermoelectric performance~\cite{Delaire2011}.

\begin{acknowledgments}
\vspace{\baselineskip}
\textit{Acknowledgments}---We acknowledge financial support from the S\~ao Paulo Research Foundation (FAPESP) under Grant Nos.~2021/12470-8, 2023/04245-0, 2023/16742-8, and 2026/15952-7. E.M. and S.V.L. acknowledge financial support from FAPESP Grant Nos.~2026/15193-9 and 2025/13810-8, respectively. L.O.D. acknowledges support from the Programa de Iniciação Científica (PIBIC) of the National Council for Scientific and Technological Development (CNPq).
F.G.G.H. and P.H.O.R. acknowledge financial support from the CNPq under Grant Nos.~306550/2023-7 and 304736/2024-4, respectively. Additional support from the INCT Advanced Quantum Materials project funded by CNPq (Grant No.~408766/2024-7), FAPESP (Grant No.~2025/27091-3), and CAPES is also gratefully acknowledged. We thank B.A. Kawata for assistance with the use of high-resolution electron microscopy to determine the film thickness. J.K.\ acknowledges support from the U.S.\ Army Research Office (through Award Nos.~W911NF-21-1-0157, W911NF-23-1-0410, and W911NF-25-2-0150), the Gordon and Betty Moore Foundation (through Grant No.~11520), and the Robert A.\ Welch Foundation (through Grant No.~C-1509).
\end{acknowledgments}

\vspace{\baselineskip}
\textit{Author contributions}---F.G.G.H., A.B., and J.K. conceived the project. P.H.O.R. and E.A. grew the PbTe films. F.T. and H.X. performed preliminary measurements at Rice University. N.M.K. assembled the terahertz magnetospectroscopy setup and performed the reported measurements at the University of S\~ao Paulo. S.V.L. assisted in the data acquisition and, with L.O.D., carried out the initial analysis. E.M. developed the analysis, the interpretation of the results, and the coupled-mode model, and wrote the first draft of the manuscript together with F.G.G.H. F.G.G.H. supervised the project. All authors discussed the results and commented on the manuscript.

\vspace{\baselineskip}
\textit{Data availability}---The data that support the findings of this article are available from the authors upon reasonable request.

\vspace{\baselineskip}
\textit{Conflicts of interest}---The authors declare no conflict of interest.

\bibliography{bibl}

\clearpage
\onecolumngrid
\setcounter{secnumdepth}{2}
\setcounter{section}{0}
\setcounter{equation}{0}
\setcounter{figure}{0}
\setcounter{table}{0}
\renewcommand{\thesection}{S\arabic{section}}
\renewcommand{\theequation}{S\arabic{equation}}
\renewcommand{\thefigure}{S\arabic{figure}}
\renewcommand{\thetable}{S\arabic{table}}

\begin{center}
{\large\bfseries Supplemental Material for\\[2pt] ``Cyclotron-Resonant Control of Phonon Magnetism and Damping in PbTe''}
\end{center}
\vspace{\baselineskip}

This Supplemental Material gives the sample growth, the measurement and the data processing (Sec.~\ref{SM-sec:experimental}), the fit with the windowed model (Sec.~\ref{SM-sec:fits}), the cyclotron resonance (CR) of the $L$ valleys (Sec.~\ref{SM-sec:valleys}), the coupled-mode model behind Eq.~(1) of the main text (Sec.~\ref{SM-sec:model}), the carrier conductivity at the phonon frequency (Sec.~\ref{SM-sec:metric}), the coupling constant (Sec.~\ref{SM-sec:regimes}) and the ionic estimate of the phonon moment (Sec.~\ref{SM-sec:literature}). Table~\ref{SM-tab:symbols} lists the notation.

\begin{table}[h]
\caption{Notation. Superscripts $\pm$ refer to the co-rotating ($\sigma^+$) and counter-rotating ($\sigma^-$) channels, defined relative to the hole cyclotron motion.}
\label{SM-tab:symbols}
\small
\centering
\begin{tabular}{@{}l>{\raggedright\arraybackslash}p{12.2cm}@{}}
\toprule
Symbol & Meaning \\
\midrule
$\sigma^\pm=\sigma_1^\pm+i\sigma_2^\pm$ & complex conductivity of each circular channel \\
$w(t)$ & time window, the same for the measured traces and for the model \\
$\nc$, $\gamma$, $\sigma_0$ & CR frequency, half width (HWHM) and amplitude of the CR line of the tilted valleys \\
$\sD=\sigma_{\rm D1}+i\sigma_{\rm D2}$ & conductivity of all holes; real and imaginary parts \\
$\nu_p$, $\Gamma_p$, $\Omega_p$ & phonon center, width (FWHM of the Lorentzian part) and plasma frequency \\
$\nph$, $\Gph$, $\Omega_0$ & the same quantities for the phonon without its coupling to the holes \\
$s$ & rms static spread of the phonon frequency \\
$\varphi$, $q^{-1}$ & phase and inverse asymmetry of the Fano line, used only in the test of Sec.~\ref{SM-sec:fisher} \\
$B^\times$ & crossing field ($\nc=\nu_p$) \\
$\Delta\nu_p$, $\Delta\Gamma$, $\geff$ & $\Delta\nu_p=\nu_p^--\nu_p^+$, $\Delta\Gamma=\Gamma_p^+-\Gamma_p^-$, $\geff=h\Delta\nu_p/(2\mu_BB)$ \\
$f_\pm$ & weights of the CR of the tilted valleys in the two channels \\
$\Lambda$ & self-energy per unit carrier conductivity, $\Sigma_\pm=-i\Lambda\sD^\pm$ (GHz per $\kS$) \\
$\Xi$ & dressing of the phonon effective charge per unit carrier conductivity (per $\kS$) \\
$g_\pm$, $\lambda$ & coupling of the phonon to the carrier mode of its channel, $g_\pm^2=\Lambda\sigma_0^\pm\gamma^\pm$, and $\lambda=2g_+^2/\nph^2$ \\
\bottomrule
\end{tabular}
\end{table}

\section{Sample, Measurement and Data Processing}\label{SM-sec:experimental}

\subsection{Sample growth}\label{SM-sec:growth}
The sample is a 520-nm-thick single-crystalline PbTe film grown by molecular-beam epitaxy (MBE) on a BaF$_2$(111) substrate, under the same conditions as earlier growth batches~\cite{Baydin2022,Kawahala2023,terahertzcavity}. BaF$_2$ has a $4\%$ lattice mismatch with PbTe, a similar linear thermal expansion coefficient ($1.8\times10^{-5}$~K$^{-1}$ for BaF$_2$ and $2.0\times10^{-5}$~K$^{-1}$ for PbTe), and is transparent from the ultraviolet ($0.2$~\textmu m) through the infrared ($10$~\textmu m) and into the terahertz range~\cite{Kaplunov_2021}; the epitaxy of PbTe on BaF$_2$(111) is well established~\cite{Lopez_Otero_1977,Springholz_1993,Rappl_1998}. Growth was carried out in a RIBER 32P system on a freshly cleaved BaF$_2$(111) slice, about $0.6$~mm thick, from a $15\times15$~mm crystal bar (Korth Kristalle GmbH), mounted on a molybdenum holder with Ga--In eutectic. The substrate was outgassed at $150$~$^\circ$C for $30$~min and thermally cleaned at $500$~$^\circ$C for $10$~min. A single effusion cell with a metal-rich Pb$_{0.505}$Te$_{0.495}$ source was used together with two Te cells that compensate for Te re-evaporation. The beam equivalent pressures, calibrated before and after growth with a Bayard--Alpert gauge at the substrate position, were $1.0\times10^{-6}$~Torr for PbTe and $6.0\times10^{-8}$~Torr for each Te cell. At a substrate temperature of $240$~$^\circ$C, the deposition rate was about $0.13$~nm\,s$^{-1}$. Reflection high-energy electron diffraction at $16$~keV showed three-dimensional island nucleation followed, after about $6$~min (${\sim}50$~nm), by coalescence into step-flow growth. PbTe/BaF$_2$ films grown under identical conditions show only the (222) Bragg peaks of film and substrate in X-ray diffraction, with a full width at half maximum of ${\sim}100$~arcsec~\cite{Rappl_1998}. The film thickness was determined by high-resolution electron microscopy. The weight of the CR of the tilted valleys corresponds to a hole density of $(0.5$--$1)\times10^{18}$~cm$^{-3}$, depending on how this line is separated from the broad background. From the CR width and the cyclotron mass, the hole mobility is about $2\times10^4~\mathrm{cm^2\,V^{-1}s^{-1}}$ at $1.6$~K (Sec.~\ref{SM-sec:mass}). The free holes come from native acceptors, metal vacancies, created by the slight Te excess that the Te cells provide during growth~\cite{Barros2004,dosAnjos2004,Barros2006}.

\subsection{Terahertz magnetospectroscopy}\label{SM-sec:thz}
Terahertz time-domain spectroscopy was performed in transmission~\cite{Baydin2021-je,Koch2023-dp} with a fiber-coupled photoconductive-antenna spectrometer (TeraFlash Pro, TOPTICA Photonics) and a cryogen-free superconducting magnet (SpectromagPT, Oxford Instruments)~\cite{castro-camus2026terahertz}. Off-axis parabolic mirrors focused the beam onto the sample, mounted over a 5-mm-diameter aperture, and collected the transmitted pulse. All measurements were made at $1.6$~K in the Faraday geometry, $\bm B\parallel\bm k\parallel[111]$ [Fig.~2(a) of the main text], for both field polarities up to $7$~T in steps of $0.1$~T. The incident pulse was polarized along $\hat{\bm x}$, and the parallel and perpendicular components were obtained from measurements with an analyzer at $\pm45^\circ$~\cite{kawahala_shaping_2025}. Combining the traces recorded at $+B$ and $-B$ separates the even and odd field responses and removes the field-independent polarization leakage into the perpendicular component~\cite{PhysRevB.100.115145} (Sec.~\ref{SM-sec:processing}).

\subsection{Data processing}\label{SM-sec:processing}
\begin{figure}[t]
  \centering
  \includegraphics[width=\linewidth]{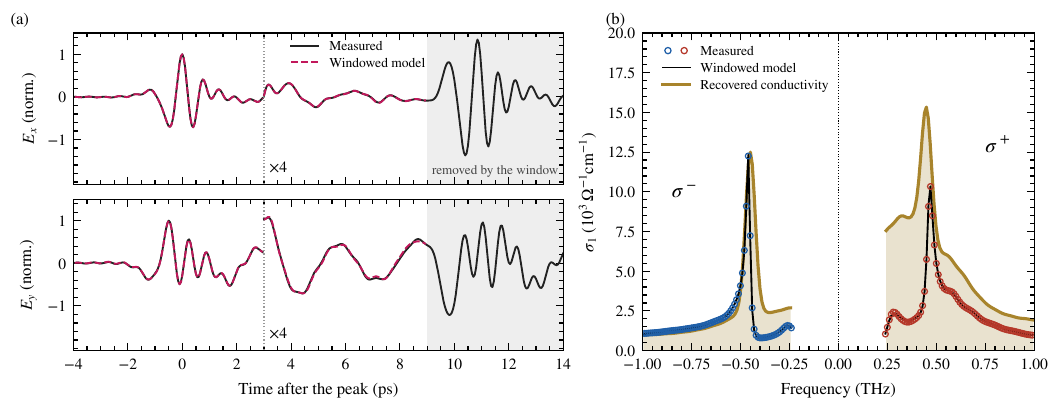}
  \caption{Effect of the time window and its correction, at $|B|=1.2$~T. (a)~Measured traces (black) and traces of the windowed model (dashed), between $0.2$ and $1.7$~THz, multiplied by $4$ after $3$~ps. The window ends at $9$~ps, before the substrate reflection (shaded), and is the same for data and model. The slow oscillation near $0.4$~THz is still present at this time. (b)~Real circular conductivity, with $\sigma_1^-$ at negative frequency. Symbols: obtained from the measured traces up to $9$~ps with Eq.~(\ref{SM-eq:thinfilm_conductivity}), and therefore affected by the window. Black line: the windowed model, treated in the same way as the data. Shaded curve: recovered conductivity of the film, the sum of holes and phonon in the same model, corrected for the window (Sec.~\ref{SM-sec:fits}). It is not a fit to the symbols; the two differ because of the window and of the approximations in Eq.~(\ref{SM-eq:thinfilm_conductivity}).}
  \label{SM-fig:window_sensitivity}
\end{figure}

An analyzer at $+45^\circ$ (D) and $-45^\circ$ (A) to the incident polarization recorded the transmitted field at both field polarities. For the conductivity spectra of Fig.~2(b) of the main text, the parallel and perpendicular components follow as
\begin{equation}
  E_{x,y}=\frac{E_{\rm D}\pm E_{\rm A}}{\sqrt{2}},\qquad
  E_{x,y}(t,B)=\frac{E_{x,y}(t,+B)\pm E_{x,y}(t,-B)}{2}.
  \label{SM-eq:field_reconstruction}
\end{equation}
The second step keeps the even part of $E_x$ and the odd part of $E_y$. A bare BaF$_2$ substrate at $B=0$ gave the reference $E_{\rm ref}(t)$. All traces are aligned at their maxima. After multiplication with the time window $w(t)$~\cite{Marulanda2025} and Fourier transformation, with time dependence $e^{-2\pi i\nu t}$, the transmissions $T_{xx}=E_x/E_{\rm ref}$ and $T_{xy}=E_y/E_{\rm ref}$ give the circular transmissions $T_\pm=T_{xx}\pm iT_{xy}$ and, in the thin-film limit~\cite{Lloyd-Hughes2012-es,Cheng2019}, the complex conductivity
\begin{equation}
  \sigma^\pm(\nu,B)=\frac{1+n_s}{Z_0d}\left[\frac{1}{T_\pm(\nu,B)}-1\right],
  \label{SM-eq:thinfilm_conductivity}
\end{equation}
with $d=520$~nm, $n_s=2.6$ for BaF$_2$ in the terahertz range and $Z_0$ the vacuum impedance. These spectra are used for display and for the comparison with the fit in Figs.~\ref{SM-fig:window_sensitivity} and \ref{SM-fig:sm-circular-conductivity-fits}. The phonon parameters come from the fit with the windowed model (Sec.~\ref{SM-sec:fits}).

\para{Time window.} The pulse reflected inside the substrate arrives $10.5$~ps after the main pulse and starts near $9.5$~ps (Fig.~\ref{SM-fig:window_sensitivity}). We use a flat window from $-4$ to $9$~ps, with edges of $0.6$~ps ($\sin^2$). At $9$~ps the oscillation of the phonon is still present, so the cut changes the phonon line [Fig.~\ref{SM-fig:window_sensitivity}(b)]. The same window is therefore applied to the model (Sec.~\ref{SM-sec:fits}).

\section{Fit with the Windowed Model}\label{SM-sec:fits}
The model is the conductivity of each circular channel, $\sigma^\pm=\sD^\pm+\sigma_{\rm ph}^\pm$, the sum of holes and phonon. It is fitted in four steps: (i)~$\sigma^\pm$ gives the transmitted spectra; (ii)~these are transformed to the time domain; (iii)~they are multiplied by the window $w(t)$ of the data, which gives the traces of the windowed model; (iv)~they are transformed back to frequency and fitted to the spectra of the measured traces, cut with the same window.

\para{Recovered conductivity.} The window acts only in step (iii). Once the windowed model agrees with the measurement, the conductivity $\sigma^\pm$ of step (i) is therefore the conductivity of the film corrected for the window. We call it the recovered conductivity [Fig.~\ref{SM-fig:window_sensitivity}(b)]; the parameters $\nu_p^\pm$ and $\Gamma_p^\pm$ of the main text belong to it. Its phonon decays completely, also after $9$~ps, where the measured trace is not used. This part of the decay is not measured: it follows from the oscillator of Eq.~(\ref{SM-eq:phonon}), with the frequency and the width fixed by the trace up to $9$~ps.

\para{Transmission.} The transmission of the film is calculated for each circular channel from its conductivity $\sigma^\pm$, with the exact expression for a film of thickness $d$ and background permittivity $\varepsilon_\infty=33$ on a substrate with index $n_s$. For analyzer $j$ (D or A), the calculated spectrum is
\begin{equation}
  \tilde E_j(\nu,B)=\tilde E_j(\nu,0)\,\frac{1}{T_0(\nu)}\left[\frac{T_++T_-}{2}\pm i\kappa_j(\nu)\frac{T_+-T_-}{2}\right](1+a_j)\,e^{2\pi i\nu\delta_j},
  \label{SM-eq:trace}
\end{equation}
where $\tilde E_j(\nu,0)$ is the measured spectrum of the film at $B=0$, $T_0$ the calculated transmission at $B=0$, $\kappa_j$ a field-independent response of the instrument to the rotated polarization, $a_j$ a small amplitude correction (prior $1\%$) and $\delta_j$ a delay. $T_\pm$ and $T_0$ contain a constant $\epsilon$, the light that passes beside the film, equal at all fields. The fit gives $\epsilon=-0.3\%$ of the transmission of the bare substrate. After steps (ii) to (iv), the calculated and the measured spectra are compared, in amplitude and phase, between $0.2$ and $1.7$~THz~\cite{HernandezWindow,Peretti2019}. The errors are $1\%$ of the signal plus the noise. The four traces of a field ($+B$ and $-B$, D and A) are fitted together.

\para{Fit to the conductivity.} Step (iv) can also be carried out with the conductivity: Eq.~(\ref{SM-eq:thinfilm_conductivity}) is applied to the cut traces of the model and of the data, and the two complex conductivities are compared, with the errors of the spectra. The constants common to all fields are kept. The result has the same field dependence: the splitting is $-2.9$~GHz at $0.8$~T and $+4.1$~GHz at $1.5$~T, and the width difference has a maximum near the crossing, $9.7$~GHz at $1.1$~T, and a second one of similar height, $10.2$~GHz at $2.8$~T, where the heavier holes reach the phonon. We use the spectra of the four traces, because they contain more information than the two conductivities.

\para{Holes.} The conductivity of the holes is a sum of cyclotron lines with positive weights $p_i$ on a grid of frequencies $\nu_i$,
\begin{equation}
  \sD^\pm(\nu)=\sum_i\frac{p_i}{\gamma_i-i(\nu\mp\nu_i)},
  \label{SM-eq:holes}
\end{equation}
where $\gamma_i$ is $0.9$ times the grid spacing ($0.08$~THz near the phonon) and negative $\nu_i$ describe the counter-rotating response. The weights are free at every field, with a weak smoothness condition and a total weight that agrees within $5\%$ with that at $B=0$. No lineshape of the CR is assumed.

\para{Phonon.} The phonon is an oscillator with plasma frequency $\Omega_p$, center $\nu_p$ and width $\Gamma_p$,
\begin{equation}
  \sigma_{\rm ph}^\pm(\nu)=-2\pi i\nu\varepsilon_0\,\frac{\Omega_p^2}{(\nu_p^\pm)^2-\nu^2-i\nu\Gamma_p^\pm},
  \label{SM-eq:phonon}
\end{equation}
averaged over a Gaussian spread of $\nu_p$ with rms $s$. $\nu_p^\pm$ and $\Gamma_p^\pm$ are free at every field; $\Omega_p$ and $s$ are common to all fields.

\para{Zero field.} The film at $B=0$ (two Drude terms and the phonon) enters every field through $T_0$. Its parameters are fitted together with all fields and, at the same time, with the zero-field traces of the film divided by those of a bare BaF$_2$ substrate, for which a smooth instrument factor is allowed. The zero-field phonon has $\nu_p=0.453$~THz, $\Omega_p=28$~THz, a Lorentzian width of $9$~GHz and $s=0.023$~THz. The total width (Voigt profile) is about $0.06$~THz. The separation into $\Gamma_p$ and $s$ is uncertain, but common to both channels and all fields; we use only the changes with field. Above about $3$~T, $\Gamma_p^-$ reaches the lower limit of the fit (about $2.5$~GHz), so that the width of this line is the static spread.

\begin{figure}[t]
  \centering
  \includegraphics[height=3.75in]{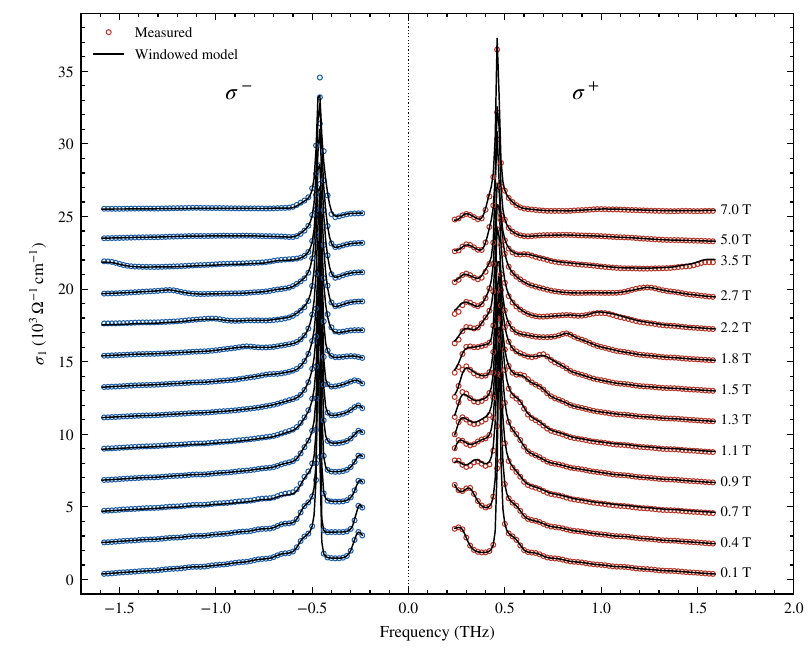}
  \caption{Real part of the circular conductivity at selected fields from $0.1$ to $7$~T from the measured traces (circles) and from the traces of the windowed model (lines). $\sigma_1^-$ is shown at negative frequency. Successive spectra are offset by $2.1\times10^3~\Omega^{-1}\,\mathrm{cm}^{-1}$. The structure below $0.4$~THz comes from the time window and is reproduced by the fit.}
  \label{SM-fig:sm-circular-conductivity-fits}
\end{figure}

The relative rms difference between data and fit is $0.2\%$ to $2.7\%$ and grows with field (Fig.~\ref{SM-fig:sm-circular-conductivity-fits}).

\subsection{Test with a Fano Line}\label{SM-sec:fisher}
The parameters of the main text come from a fit with a symmetric phonon line of constant strength. We repeated the whole analysis with a Fano line, that is, with a free phase $\varphi^\pm$ of the oscillator, $\sigma_{\rm ph}^\pm\to e^{i\varphi^\pm}\sigma_{\rm ph}^\pm$, at every field and in each channel. Near the center of the line this corresponds to the Fano form with the inverse asymmetry $q^{-1}=\tan(\varphi/2)$; $q^{-1}=0$ is the symmetric line. The widths have the same two maxima, and the width difference reaches $13.6\pm0.9$~GHz at $1.1$~T. The splitting has the same change of sign in regime~II, from $-5.4\pm1.4$~GHz at $0.8$~T to $+6.4\pm1.5$~GHz at $1.5$~T, but it is negative again between $2$ and $3.5$~T. With the Fano line, Eq.~(\ref{SM-eq:Sigma}) gives $\Lambda=1.11\pm0.08$~GHz per $\kS$, equal within the errors to the value of the main text. In $\sigma^+$, $q^{-1}$ is $0.19\pm0.04$ at $1.2$~T and between $0.15$ and $0.27$ from $2$ to $3.5$~T.

The center of a line is correlated with its asymmetry, so that the errors of the splitting in regime~II are four times larger than with the symmetric line, whereas the misfit is only $2\%$ smaller. We therefore use the symmetric line in the main text. If the strength of the line is free as well, the four parameters of each channel are strongly correlated. The change of sign of the splitting remains, but the width difference is no longer determined.

\subsection{Cyclotron Mass, Crossing Field and Regimes}\label{SM-sec:mass}
We describe the hole conductivity of Eq.~(\ref{SM-eq:holes}) between $0.16$ and $1.7$~THz and from $0.1$ to $3.5$~T, where the CR of the tilted valleys lies in this band, by two groups of holes and a constant background. Each group follows Eq.~(\ref{SM-eq:fvalley}), with one weight, one ratio $f_-/f_+$ and a half width that is linear in $B$ for all fields. The heavier group has one mass. The cyclotron frequency of the tilted valleys is free at every field and in each channel; it is shown in Fig.~2(c) of the main text. A fit of $\nc=eB/(2\pi m_{\rm c})$ through the origin gives $0.067\,m_e$ in $\sigma^+$ and $0.072\,m_e$ in $\sigma^-$, which carries less weight. We use $m_{\rm c}=(0.067\pm0.003)\,m_e$. The fitted $\nc^+$ reaches $\nu_p=0.449$~THz at $B^\times=1.19\pm0.01$~T (error of the fit), and $\nc^-$ at $1.20$~T. Between $0.8$ and $1.4$~T the fitted frequencies lie up to $11\%$ below the linear law, which crosses the phonon at $1.08$~T.

The half width of the narrow line is $\gamma=0.22$~THz at the crossing. It gives a scattering time $\tau=1/(2\pi\gamma)=0.7$~ps and a hole mobility $\mu=e\tau/m_{\rm c}=2\times10^4~\mathrm{cm^2\,V^{-1}s^{-1}}$ at $1.6$~K. Regime~II of the main text is $|\nc-\nu_p|\le0.2$~THz ($0.59$--$1.57$~T). It is a labeling convention, and no result depends on it.

The heavier group has a cyclotron mass of $0.16\,m_e$ and a ratio $f_-/f_+$ of $0.23$. It reaches the phonon frequency near $2.6$~T, with a broad line, and produces the second maximum of $\sigma_{\rm D1}^\pm(\nu_p)$ in Fig.~4(b) of the main text. All results that involve $\sD^\pm$ contain both lines.

\section{Cyclotron Resonance of the \texorpdfstring{$L$}{L} Valleys}\label{SM-sec:valleys}
The holes occupy the four $L$ valleys, ellipsoids of revolution with transverse and longitudinal masses $m_t$ and $m_l=Km_t$~\cite{Burke1970,Jensen1978,Akiba2018}. For $\bm B\parallel[111]$, one valley has its axis $\hat{\bm n}$ along $\bm B$, and three are tilted by $\theta=\arccos(1/3)=70.53^\circ$, at azimuths $\varphi_v=0,\,2\pi/3,\,4\pi/3$ about $\bm B$. For a parabolic band the velocity is $\bm v=W\bm p$, with the inverse-mass tensor $W=m_t^{-1}(1-\hat{\bm n}\hat{\bm n})+m_l^{-1}\hat{\bm n}\hat{\bm n}$, and the drift momentum obeys $\dot{\bm p}=e\bm E+e\bm v\times\bm B-\bm p/\tau$ (holes, charge $+e$). In the Faraday geometry the in-plane motion is set by the in-plane block of $W$, which is diagonal in axes along and perpendicular to the projection of $\hat{\bm n}$,
\begin{equation}
  W_\parallel=\mathrm{diag}(W_1,W_2),\qquad W_1=\frac{\cos^2\theta}{m_t}+\frac{\sin^2\theta}{m_l},\qquad W_2=\frac{1}{m_t}.
  \label{SM-eq:Wpar}
\end{equation}
The in-plane motion is harmonic at $\omega_{\rm c}=eB(W_1W_2)^{1/2}$, so that
\begin{equation}
  m_{\rm c}=\frac{m_t}{(\cos^2\theta+K^{-1}\sin^2\theta)^{1/2}},
  \label{SM-eq:mc}
\end{equation}
and the orbits in momentum, position and velocity are ellipses with axis ratio
\begin{equation}
  \frac{b}{a}=\left(\frac{W_1}{W_2}\right)^{1/2}=\left(\cos^2\theta+K^{-1}\sin^2\theta\right)^{1/2}.
  \label{SM-eq:ba}
\end{equation}

\para{Circular weights.} The conductivity of one tilted valley with $n_v$ holes is $\sigma_v(\omega)=n_ve^2[(\tau^{-1}-i\omega)W_\parallel^{-1}-eBJ]^{-1}$, with $J=\left(\begin{smallmatrix}0&1\\-1&0\end{smallmatrix}\right)$. In the circular basis in which the hole CR is resonant at positive frequency ($\sigma^+$), its diagonal elements are
\begin{equation}
  \sigma_v^{\pm\pm}(\nu)=\sigma_{T,v}\left[f_\pm\,\mathcal{L}(\nu-\nc)+f_\mp\,\mathcal{L}(\nu+\nc)\right],\qquad \mathcal{L}(y)=\frac{1}{1-iy/\gamma},
  \label{SM-eq:fvalley}
\end{equation}
with $\sigma_{T,v}=n_ve^2\tau(W_1+W_2)/2$ and
\begin{equation}
  f_\pm=\frac{(W_2^{1/2}\pm W_1^{1/2})^2}{2(W_1+W_2)}=\frac{(1\pm b/a)^2}{2[1+(b/a)^2]},\qquad f_++f_-=1 .
  \label{SM-eq:fpm}
\end{equation}
These are the weights of the circular components of the velocity ellipse, whose amplitudes are proportional to $(a\pm b)/2$, so that the construction with radii $R_\pm$ in the main text is exact for parabolic bands. The off-diagonal element $\sigma_v^{+-}$ acquires a factor $e^{\pm2i\varphi_v}$ when the valley is rotated and cancels in the sum over the three tilted valleys. The circular basis therefore diagonalizes the total response: each phonon couples only to the carrier conductivity of its own channel, which contains the resonance at $+\nc$, with weight $f_\pm$, and the tail of the conjugate pole at $-\nc$. For $K=13$~\cite{Burke1970,Jensen1978,Akiba2018}, Eqs.~(\ref{SM-eq:mc})--(\ref{SM-eq:fpm}) give $b/a=0.424$, $m_{\rm c}=2.36\,m_t$, $f_+=0.859$, $f_-=0.141$ and $f_-/f_+=0.164$ ($0.146$--$0.177$ for $K=10$--$16$); with $m_{\rm c}=0.067\,m_e$, $m_t=(0.028\pm0.001)\,m_e$. The joint fit of Sec.~\ref{SM-sec:mass} gives a weight of the CR in $\sigma^-$ of $0.15$ times that in $\sigma^+$. Nonparabolicity makes the masses energy dependent; within $K=10$--$16$ it changes $f_-/f_+$ by about $\pm10\%$. For a coupling that acts on all valleys as the same force, the couplings of the phonon to the resonant carrier modes of the two channels scale as $g_-^2/g_+^2=f_-/f_+$, while the constant $\Lambda$ of Eq.~(\ref{SM-eq:Sigma}) is common to both.

\para{Longitudinal valley.} The valley along $\bm B$ has a circular orbit ($f_+=1$) and the lighter mass $m_t$. Its CR would rise at about $1.0$~THz\,T$^{-1}$ and cross the phonon at about $0.45$~T ($K=13\pm3$), and for equal populations it would carry $36\%$ of the in-plane Drude weight, all in $\sigma^+$. This CR is not resolved in this film. If present, it is contained in the measured distribution of cyclotron frequencies and therefore in $\sD^+$.

\para{Terminology.} In the terminology of Ref.~\cite{Juraschek2025}, the circularly polarized $\Gamma$-point TO modes of bulk PbTe are axial but achiral phonons. We therefore label them by their sense of rotation relative to the hole cyclotron motion, as co-rotating or counter-rotating.

\section{Coupled-Mode Model}\label{SM-sec:model}
This section derives Eq.~(1) of the main text and the relations between the phonon parameters and the carrier conductivity. Angular frequencies are $\omega=2\pi\nu$.

\subsection{Equations of Motion}\label{SM-sec:eom}
Let $\bm x$ be the in-plane displacement of the carriers (density $n$, charge $e$) and $\bm u$ the TO displacement (density $N$ of ion pairs, reduced mass $\mu$, Born charge $Z$), both uniform over the film. We couple them through a kinetic term and a friction term, per unit volume,
\begin{equation}
  \mathcal{L}_{\rm int}=n\eta\,\dot{\bm x}\cdot\dot{\bm u},\qquad
  \mathcal{F}_{\rm int}=\frac{n\zeta}{2}(\dot{\bm x}-\dot{\bm u})^2\geq0,
  \label{SM-eq:lag}
\end{equation}
added to the Lagrangian of the carriers in the field $\bm B$, the lattice term $(N\mu/2)(\dot{\bm u}^2-\omega_0^2\bm u^2)$, the coupling to the terahertz field, $(ne\bm x+NZ\bm u)\cdot\bm E$, and the intrinsic dissipation of the two subsystems. For $e^{-i\omega t}$, one circular channel gives
\begin{equation}
  \bm x=\chi(\omega)\left[e\bm E-V(\omega)\bm u\right],\qquad
  \mu\left(\omega_0^2-\omega^2-i\omega\Gamma'_0\right)\bm u=Z\bm E-\frac{n}{N}V(\omega)\,\bm x,
  \label{SM-eq:eom}
\end{equation}
with the reciprocal coupling
\begin{equation}
  V(\omega)=-\eta\,\omega^2+i\omega\zeta .
  \label{SM-eq:K}
\end{equation}
Here $\chi$ is the response of one carrier to a force, related to the measured carrier conductivity of the channel by $\sD=-i\omega ne^2\chi$. We assume that the lattice acts on every carrier as a uniform in-plane force, so that the same $\chi$ describes the response to $e\bm E$ and to $-V\bm u$ (field-like coupling). The diagonal friction forces add to the carrier relaxation and to the phonon damping and are contained in $\sD$ and in $\Gamma'_0=2\pi\Gph$. $V$ vanishes at $\omega=0$: a static coupling $\kappa\,\bm x\cdot\bm u$ would make the energy unbounded below, because free carriers have no restoring force, and would produce a growing mode. Near the phonon only $V(\omega_0)$ enters, so that the analysis of Sec.~\ref{SM-sec:regimes} does not depend on the form of Eq.~(\ref{SM-eq:K}).

\subsection{Phonon Self-Energy}\label{SM-sec:selfenergy}
Eliminating $\bm x$ gives the inverse phonon propagator
\begin{equation}
  \mathcal{G}_\pm^{-1}(\omega)=\omega_0^2-\omega^2-i\omega\Gamma'_0-\frac{i}{\omega}\,\frac{V(\omega)^2}{N\mu e^2}\,\sD^\pm(\omega),
  \label{SM-eq:G}
\end{equation}
in which the carrier density and mass enter only through $\sD^\pm$. Near the phonon, $\omega_0^2-\omega^2\simeq2\omega_0(\omega_0-\omega)$, and in ordinary frequency the pole lies at $\nu_p^\pm-i\Gamma_p^\pm/2=\nph-i\Gph/2+\Sigma_\pm(\nu_p^\pm)$, with
\begin{equation}
  \Sigma_\pm(\nu)=-i\Lambda\,\sD^\pm(\nu),\qquad \Lambda=\frac{V(\omega_0)^2}{4\pi N\mu e^2\omega_0^2}.
  \label{SM-eq:Sigma}
\end{equation}
This is Eq.~(1) of the main text. For real $\Lambda>0$, the carriers broaden the phonon by $2\Lambda\sigma_{\rm D1}$ and shift it by $\Lambda\sigma_{\rm D2}$. In SI units, $1$~GHz per $\kS$ is $10^4$~Hz\,m\,S$^{-1}$. The channel-odd combinations are
\begin{equation}
  \Delta\Gamma=\Gamma_p^+-\Gamma_p^-=2\Lambda\,(\sigma_{\rm D1}^+-\sigma_{\rm D1}^-),\qquad
  \Delta\nu_p=\nu_p^--\nu_p^+=\Lambda\,(\sigma_{\rm D2}^--\sigma_{\rm D2}^+).
  \label{SM-eq:odd}
\end{equation}

\para{Mode form.} For the resonant part of the carrier response, $\Sigma_\pm$ is the self-energy of a phonon coupled to one damped carrier mode, $g_\pm^2/(\nu-\nc^\pm+i\gamma^\pm)=-i\Lambda\sD^\pm(\nu)$, that is, of the matrix
\begin{equation}
  \mathcal{D}^\pm=\begin{pmatrix}\nc^\pm-i\gamma^\pm&g_\pm\\ g_\pm&\nph-i\Gph/2\end{pmatrix},
  \qquad g_\pm^2=\Lambda\,\sigma_0^\pm\gamma^\pm ,
  \label{SM-eq:D2}
\end{equation}
whose eigenvalues are the complex frequencies of the coupled modes. Since $\pi\sigma_0^\pm\gamma^\pm$ is the spectral weight of the carrier term, the coupling of the phonon to the carrier mode grows as the square root of the carrier weight of its channel. With the measured conductivity and $\Lambda=1.19$~GHz per $\kS$, $|\Sigma|\le0.01$~THz, small compared with $\gamma\simeq0.2$~THz, so that the self-energy describes the phonon-like eigenvalue to second order in $g$.

\para{Relation to the three-mode model.} Cheng et al.~\cite{Cheng2020} coupled the cyclotron mode to phonons at $\pm\omega_0$,
\begin{equation}
  H_{\rm C}=\begin{pmatrix}a&g_{ep}&g_{ep}\\g_{ep}&b&0\\g_{ep}&0&-b\end{pmatrix},\qquad a=\hslash\omega_{\rm cr},\quad b=\hslash\omega_0,
  \label{SM-eq:HC}
\end{equation}
whose secular equation, $(E-a)(E^2-b^2)-2g_{ep}^2E=0$, gives at low field a splitting of the two circular phonons of $\omega_{\rm cr}\lambda/(1+\lambda)$ in angular frequency, with
\begin{equation}
  \lambda=2g_{ep}^2/b^2 .
  \label{SM-eq:lambda}
\end{equation}
Equation~(\ref{SM-eq:HC}) is the undamped limit of Eq.~(\ref{SM-eq:D2}) for a circular orbit, in which $\sD^-$ is the off-resonant tail of the co-rotating CR and $g_+=g_{ep}/h$; the dimensionless coupling is then $\lambda=2g_+^2/\nph^2$.

\subsection{Dressed Charge}\label{SM-sec:sigma}
Eliminating $\bm x$ also changes the force of the field on the lattice, $Z\bm E\to Z_{\rm eff}\bm E$, and the current $\bm j=ne\dot{\bm x}+NZ\dot{\bm u}$ carries the same factor,
\begin{equation}
  Z_{\rm eff}^\pm=Z\left[1-i\,\Xi\,\frac{\omega_0}{\omega}\,\sD^\pm(\omega)\right],\qquad \Xi=\frac{V(\omega_0)}{NZe\,\omega_0} .
  \label{SM-eq:Zeff}
\end{equation}
With the phonon plasma frequency $(2\pi\Omega_0)^2=NZ^2/(\varepsilon_0\mu)$, Eqs.~(\ref{SM-eq:Sigma}) and (\ref{SM-eq:Zeff}) give, for any complex $V$,
\begin{equation}
  \Lambda=\pi\varepsilon_0\Omega_0^2\,\Xi^2 .
  \label{SM-eq:LambdaXi}
\end{equation}
For a single field-like coupling, the damping of the phonon and the dressing of its charge are therefore fixed by one constant. The relation fails if the coupling is not a uniform force on the carriers (for instance, a deformation potential acting on intraband excitations), if the phonon also couples to another electronic continuum, or if part of the measured asymmetry has another origin. The dressing of the charge makes the phonon line asymmetric. For $\Lambda=1.19$~GHz per $\kS$, the asymmetry expected in $\sigma^+$ at the crossing is about four times larger than that found in the test of Sec.~\ref{SM-sec:fisher}, and of opposite sign. A single field-like coupling therefore does not describe the data completely, and the fit of $\Lambda$ includes only the self-energy, Eq.~(\ref{SM-eq:Sigma}).

\section{Carrier Conductivity at the Phonon Frequency}\label{SM-sec:metric}
Figure~4(b) of the main text shows the real part of the conductivity of the holes at the phonon frequency, $\sigma_{\rm D1}^\pm(\nu_p)$, from the fit of the traces. At $0.1$~T it is $1.8$ and $1.7~\kS$ in $\sigma^+$ and $\sigma^-$. In $\sigma^+$ it rises to a maximum of $6.9~\kS$ at $1.1$~T, has a shoulder of $4.5~\kS$ between $2$ and $2.7$~T, where the heavier holes reach the phonon frequency, and falls below $1.5~\kS$ above $4.5$~T. In $\sigma^-$ it stays between $1.5$ and $2.2~\kS$ up to $3$~T. The ratio $\sigma_{\rm D1}^+/\sigma_{\rm D1}^-$ is $3.1$ at the crossing and approaches one near $6$~T. The imaginary part [Fig.~4(c) of the main text] is larger in $\sigma^+$ than in $\sigma^-$ at low field and smaller above the crossing; this gives the sign change of the splitting. $\sigma_{\rm D2}^+$ itself first reaches zero at $1.4$~T.

\section{Coupling Constant and Coupled Modes}\label{SM-sec:regimes}

\subsection{Determination of \texorpdfstring{$\Lambda$}{Lambda}}\label{SM-sec:lambda}
$\Lambda$ is obtained from the time traces and not from the points of Fig.~3 of the main text. In this fit, the phonon has one bare frequency and width for all fields and channels, and changes only through Eq.~(\ref{SM-eq:Sigma}), with $\sD^\pm$ of the same fit evaluated at $\nph$. The result is $\Lambda=1.19\pm0.09$~GHz per $\kS$ (Table~\ref{SM-tab:fits}). A least-squares comparison of Eq.~(\ref{SM-eq:odd}) with the free fit of the main text gives $1.1$~GHz per $\kS$ from $\Delta\nu_p$ alone and $1.1$~GHz per $\kS$ from $\Delta\Gamma$ alone, with correlation coefficients of $0.90$ and $0.83$.

\begin{table}[t]
\caption{Fits of the time traces at $70$ fields. Misfit: value of the minimized function divided by that of the fit with one real $\Lambda$.}
\label{SM-tab:fits}
\footnotesize
\centering
\begin{tabular}{@{}>{\raggedright\arraybackslash}p{6.4cm}>{\raggedright\arraybackslash}p{4.6cm}c@{}}
\toprule
Phonon & Result (GHz per $\kS$) & Misfit\\
\midrule
one real $\Lambda$ & $1.19\pm0.09$ & $1$\\
one complex $\Lambda$ & $1.27-0.31i$ & $0.99$\\
$\nu_p^\pm$, $\Gamma_p^\pm$ free at every field & Fig.~3 of the main text & $0.90$\\
\bottomrule
\end{tabular}
\end{table}

\para{Dependence on the analysis.} The error of $\Lambda$ is the standard error of the fit and does not include the choice of the model. The minimum is broad: when $\Lambda$ is held at $0.5$ or $2.0$~GHz per $\kS$ and all other parameters are fitted again, the misfit is $2$--$3\%$ larger. Different zero-field traces of the film and of the bare substrate give the same value within $0.05$~GHz per $\kS$. Other descriptions of the traces shift it: we obtain $0.5$~GHz per $\kS$ without the constant $\epsilon$ of Eq.~(\ref{SM-eq:trace}), and $1.5$~GHz per $\kS$ with the substrate reflections included in the model and traces up to $27$~ps.

\subsection{No Anticrossing}\label{SM-sec:regII}
\begin{figure}[t]
  \centering
  \includegraphics[width=\linewidth]{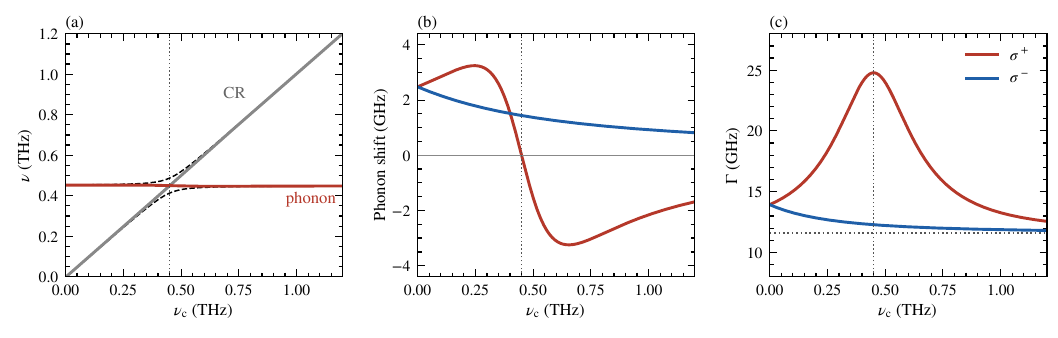}
  \caption{Phonons coupled to the CR of their own channel, for a circular orbit: eigenvalues $\tilde\nu=\nu-i\Gamma/2$ of Eq.~(\ref{SM-eq:D2}) as a function of the CR frequency $\nc$, with $\nph=0.450$~THz, $\Gph=0.012$~THz, $g=0.037$~THz and $\gamma=0.22$~THz. The CR lies at $+\nc$ for the co-rotating phonon (red, $\sigma^+$) and at $-\nc$ for the counter-rotating one (blue, $\sigma^-$). Vertical dotted line: crossing, $\nc=\nph$. (a)~Frequencies of the two modes in $\sigma^+$. Without damping (dashed), they anticross by $2g=0.07$~THz. With damping, $g<\delta$ and the CR (gray) and the phonon (red) cross. (b)~Shift of the two phonons from $\nph$. The distance between the curves is the splitting, which changes sign close to the crossing. (c)~Full width of the two phonons, with the largest difference at the crossing. Horizontal dotted line: $\Gph$.}
  \label{SM-fig:anticross}
\end{figure}

For a phonon coupled with strength $g$ to a damped mode of the same frequency and half width $\gamma$, the eigenvalues of Eq.~(\ref{SM-eq:D2}), the complex frequencies $\tilde\nu_{1,2}=\nu_{1,2}-i\Gamma_{1,2}/2$ of the two modes, are
\[
  \tilde\nu_{1,2}=\nph-\frac{i}{2}\Bigl(\gamma+\frac{\Gph}{2}\Bigr)\pm\sqrt{g^2-\delta^2},\qquad \delta=\frac{1}{2}\Bigl(\gamma-\frac{\Gph}{2}\Bigr).
\]
For $g>\delta$ the frequencies $\nu_{1,2}$ separate by $2(g^2-\delta^2)^{1/2}$ and the modes anticross~\cite{Novotny2010}. For $g<\delta$ the frequencies coincide and only the widths $\Gamma_{1,2}$ separate: the modes cross, and the coupling broadens the phonon, by $2g^2/\gamma$ for $g\ll\delta$, which is the broadening $2\Lambda\sigma_{\rm D1}$ of Eq.~(\ref{SM-eq:Sigma}) at resonance. The CR of the tilted valleys has a weight $\sigma_0^+\gamma^+=1.1$~THz\,$\kS$ in $\sigma^+$. With $\Lambda=1.19\pm0.09$~GHz per $\kS$ this gives $g_+=0.037\pm0.002$~THz and $\lambda=2g_+^2/\nph^2=0.013$. This lies below $\delta=0.11$~THz, so the modes cross (Fig.~\ref{SM-fig:anticross}).

\suppressfloats[t]

\subsection{Splitting and Damping for a Circular Orbit}\label{SM-sec:onecoupling}
For a circular orbit, $\sD^-$ is the tail of the same CR at $-\nc$. With $x_\pm=\nph\mp\nc$ the detunings of the two circular phonons from the CR, Eq.~(\ref{SM-eq:Sigma}) shifts them by $\Lambda\sigma_{\rm D2}^\pm=g^2x_\pm/(x_\pm^2+\gamma^2)$ and broadens them by $2\Lambda\sigma_{\rm D1}^\pm=2g^2\gamma/(x_\pm^2+\gamma^2)$, so that, to first order in $g^2$ and for $\Gph\ll\gamma$,
\begin{equation}
  \nu_p^+-\nu_p^-=\frac{2g^2\nc\,(\nph^2-\nc^2-\gamma^2)}{P},\qquad
  \Gamma_p^+-\Gamma_p^-=\frac{8g^2\gamma\,\nph\nc}{P},
  \label{SM-eq:circsplit}
\end{equation}
with $P=(x_+^2+\gamma^2)(x_-^2+\gamma^2)$ and $+$ the channel that co-rotates with the carriers. The splitting and the width difference are not largest at the same field, because they come from the imaginary and the real part of the same resonance [Fig.~\ref{SM-fig:anticross}(b,c)]. The CR pushes the co-rotating phonon away from its own frequency, up while it lies below the phonon and down once it lies above. At the crossing the push changes sign, whereas the absorption by the carriers, and with it the width, is largest. The counter-rotating phonon is far from the resonance and keeps a small positive shift, so that the splitting vanishes slightly below the crossing. This splitting, between the two circular phonons, is distinct from the anticrossing of one phonon with the CR of its own channel, which the damping prevents (Sec.~\ref{SM-sec:regII}). The ratio of the two, $(\nph^2-\nc^2-\gamma^2)/(4\gamma\nph)$, does not depend on $g$. For a narrow CR, $\gamma\to0$ at fixed carrier weight, and hence at fixed $g$ [Eq.~(\ref{SM-eq:D2})], the linewidth difference vanishes and the splitting tends to $2g^2\nc/(\nph^2-\nc^2)$, the first-order result of Eq.~(\ref{SM-eq:HC}), which is $\lambda\nc$ at low field: the coupling appears only in the splitting. Because $x/(x^2+\gamma^2)$ takes the same value at $x$ and at $\gamma^2/x$, the shifts of the two phonons coincide when $\gamma^2=x_+x_-=\nph^2-\nc^2$, while their broadenings still differ: the coupling then appears only in the damping. For larger $\gamma$, the co-rotating phonon lies below the counter-rotating one. In the PbTe film, $\gamma\simeq0.2$~THz is smaller than $\nph=0.45$~THz, so that the co-rotating phonon lies above the counter-rotating one at low field and below it once $\nc^2>\nph^2-\gamma^2$. This is the sign change of Fig.~3(c) of the main text. For a circular orbit it is expected at $\nc=0.40$~THz, that is, at $0.97$~T; with the measured conductivity, which contains the elliptical orbits and the heavier holes, Eq.~(\ref{SM-eq:odd}) gives $1.1$~T, and the measured splitting vanishes at $1.3$~T.

\para{Application to Cd$_3$As$_2$.} In the Cd$_3$As$_2$ film of Ref.~\cite{Cheng2020}, the CR appears in one circular channel only, as for a circular orbit, so that Eq.~(\ref{SM-eq:HC}) applies once the CR and the phonons are damped, $a\to h(\nc-i\gamma)$ and $\pm b\to h(\pm\nph-i\Gph/2)$. Its CR is broader than that of PbTe: the half width, $0.75$--$0.9$~THz below $1$~T, exceeds the phonon frequency, $0.67$~THz. Reference~\cite{Cheng2020} related this width to the absence of an anticrossing in the CR, but obtained $\lambda\simeq0.09$ from the phonon splitting with the undamped model, without considering the effect of the width on the phonons. In Cd$_3$As$_2$, where $\gamma>\nph$, $\gamma^2$ exceeds $\nph^2-\nc^2$ at every field, so Eq.~(\ref{SM-eq:circsplit}) has the reversed sign at every field. With $\lambda=0.09$, a phonon width of $0.12$~THz and $\gamma=0.78$~THz at $6$~kG~\cite{Cheng2020}, the damped Eq.~(\ref{SM-eq:HC}) places the co-rotating phonon $0.008$--$0.012$~THz below the counter-rotating one at $6$~kG, for $\nc=0.56$--$0.66$~THz (from $m_{\rm c}$ and from the fitted CR), whereas it is observed $0.04$~THz above it~\cite{Cheng2020}. A splitting of the observed sign at this field requires $\lambda\gtrsim0.6$, which would broaden the zero-field phonon by about $0.2$~THz, more than its measured width; $\lambda=0.09$ itself broadens it by $0.03$~THz. The observed splitting also keeps its sign and size up to $2$~T, where the CR lies near $2$~THz [Figs.~2(d) and 3(e) of Ref.~\cite{Cheng2020}], whereas a CR above the phonon lowers the co-rotating phonon. Within this model, the splitting of Cd$_3$As$_2$ therefore does not measure the coupling to the CR, which would appear mainly in the phonon width, whose field dependence is not reported in Ref.~\cite{Cheng2020}.

\subsection{High-Field Splitting}\label{SM-sec:highfield}
For $\nc\gg\nph,\gamma$, the two carrier poles contribute off-resonant tails, $\operatorname{Im}\mathcal L(\nu\mp\nc)\simeq\mp(\gamma/\nc)(1\pm\nu/\nc)$. For a real uniform-force coupling, Eq.~(\ref{SM-eq:odd}) then gives, with $\sigma_T$ the sum of $\sigma_{T,v}$ over the tilted valleys,
\begin{equation}
  \Delta\nu_p\simeq\frac{2\Lambda(f_+-f_-)\sigma_T\gamma}{\nc},\qquad
  \Delta\Gamma\simeq\frac{8\Lambda(f_+-f_-)\sigma_T\gamma^2\nph}{\nc^3}.
  \label{SM-eq:tail}
\end{equation}
The leading even term of $\operatorname{Re}\mathcal L$ falls as $\nc^{-2}$ in each channel and cancels in $\Delta\Gamma$. At fixed Drude weight, width, $\Lambda$ and mass, the CR contribution to $\geff$ therefore falls as $B^{-2}$ and that to $\Delta\Gamma$ as $B^{-3}$, while a field-linear splitting independent of the CR would add a constant to $\geff$.

Between $6$ and $7$~T the measured splitting is $0.7\pm0.6$~GHz, that is, $\geff=0.004\pm0.003$, while Eq.~(\ref{SM-eq:odd}) with $\Lambda=1.19$~GHz per $\kS$ gives $1.6$~GHz. The value $0.043\pm0.006$ measured on a different film at $50$~K between $9$ and $25$~T~\cite{Baydin2022} would correspond to a splitting of $8.4$~GHz at $7$~T.

\section{Ionic Estimate and Earlier Measurements}\label{SM-sec:literature}
The harmonic first-principles phonon magneton of PbTe is $\mu_{\rm ph}=0.02\,\mu_{\rm N}$ (Table~I of Ref.~\cite{Juraschek2019}, for a TO frequency of $1.4$~THz). Each circular branch then shifts by $\pm\mu_{\rm ph}B$, so that $g^*=\mu_{\rm ph}/\mu_B=0.02\,m_e/m_p=1.1\times10^{-5}$ in the definition used here. Reference~\cite{Baydin2022} quotes ${\sim}6\times10^{-5}$ instead, the entry $\Delta\Omega/\Omega_0$ for PbTe at $50$~T in Table~I of Ref.~\cite{Juraschek2019}, which equals $g^*$ at that field ($h\times1.4~{\rm THz}\simeq2\mu_B\times50$~T); Eq.~(10) of Ref.~\cite{Juraschek2019}, with the tabulated $\mu_{\rm ph}$ and TO frequency, gives $1.1\times10^{-5}$ for that entry. The splitting measured in PbTe between $9$ and $25$~T at $50$~K gives $g^*=0.043\pm0.006$~\cite{Baydin2022}, about $4\times10^3$ times larger. It was described by field-induced morphic changes of the lattice symmetry with strong anharmonicity~\cite{Anastassakis1971,Anastassakis1972b,Anastassakis1972}, with the CR far above the phonon.

In Pb$_{1-x}$Sn$_x$Te at $12$~K~\cite{Hernandez2023}, $g^*=0.12\pm0.02$ for the lowest TO mode at $x=0.24$, and in the topological crystalline insulator phase $g^*$ changes sign and reaches $-1.2$ and $3.3$ for the two TO modes; the increase on the trivial side was reproduced by the adiabatic orbital response of the band-edge electrons to the circular lattice motion~\cite{Ren2021}, which does not involve the CR. In Cd$_3$As$_2$ the CR crosses a phonon near $0.67$~THz, and $\lambda\simeq0.09$ was obtained from the low-field splitting with the undamped three-mode model~\cite{Cheng2020}; Sec.~\ref{SM-sec:onecoupling} adds the damping of its CR.

\end{document}